\pdfoutput=1
\documentclass[conference]{IEEEtran}

\usepackage[T1]{fontenc}
\usepackage{amsmath}
\usepackage{graphicx}
\usepackage{booktabs}
\usepackage{xcolor}
\usepackage{url}

\newcommand{\fig}[1]{\includegraphics[width=\columnwidth]{#1.png}}

\begin{document}

\title{Calibration-Based Noisy Simulators versus Real Quantum Hardware Across Sessions}

\author{\IEEEauthorblockN{Asif Mohammed Saad}
\IEEEauthorblockA{Department of Computer Science, Tulane University\\ New Orleans, LA, USA\\ asaad2@tulane.edu}}

\maketitle

\begin{abstract}
Calibration-based noisy simulators are a common way to predict how a circuit will run on quantum hardware. We test that prediction on two IBM Heron processors and IQM Garnet, running twelve circuits from four families (GHZ, Bernstein--Vazirani, Grover, QFT round trip) in seven sessions over five weeks and simulating every job with the calibration captured at submission. The simulator over-predicts fidelity on all three devices, by 0.085 to 0.114 on average (95\% CIs exclude zero), and the gap grows with two-qubit gate count, reaching 0.30 on QFT circuits. The device ranking was the same in every session, while session-to-session variation was significant on both IBM devices and only weakly related to calibration values. The estimated success probability, computed from calibration alone, predicts held-out fidelity nearly as well as the simulator (mean absolute error 0.085 vs.\ 0.079), and rescaling two error rates per device, fitted on the first three sessions, roughly halves the simulator's error on the four later ones. Raw data and code are openly available.
\end{abstract}

\begin{IEEEkeywords}
quantum computing, benchmarking, noise models, calibration drift
\end{IEEEkeywords}

\section{Introduction}
Before running a circuit on a quantum processor, users often simulate it with a noise model built from the device's published calibration: gate errors, readout errors and coherence times. Such simulators guide circuit design, compilation and the choice of device. How closely they match the hardware, and whether that match holds from one day to the next, is rarely measured on devices from more than one vendor at once.

Cross-platform benchmarks compare devices with each other~\cite{linke2017comparison,murali2019fullstack,tomesh2022supermarq,li2023qasmbench,lubinski2023application}; noise-model studies compare a simulator with one device~\cite{georgopoulos2021modelling}; drift studies follow one device over time~\cite{proctor2020drift,dasgupta2020stability}. Proctor et al.\ found that error rates measured with random circuits do not predict the performance of structured programs~\cite{proctor2022measuring}. We combine these views: on three devices from two vendors we run the same circuits in seven sessions and simulate every job with the calibration recorded at submission.

Contributions:
\begin{itemize}
  \item RQ1: the simulator over-predicts fidelity on all three devices (mean gap $-0.085$ to $-0.114$); the gap is small for circuits with few two-qubit gates and reaches 0.30 on deep QFT circuits.
  \item RQ2: the device ranking held in all seven sessions; session-to-session variation is significant on both IBM devices and only weakly linked to calibration values.
  \item C1: the estimated success probability (ESP), computed from calibration alone, predicts held-out fidelity nearly as well as the full simulator and far better than gate-count baselines.
  \item C2: two error-rate scale factors per device, fitted on the first three sessions, roughly halve the simulator's error on the four later sessions.
  \item An open dataset of raw counts with the calibration snapshot of every job, and the code to reproduce all results.
\end{itemize}

\section{Related Work}
\textit{Cross-device benchmarking.} Linke et al.\ ran identical algorithms on a superconducting and a trapped-ion five-qubit device and found that circuits needing more connectivity benefit from the better-connected system~\cite{linke2017comparison}; Murali et al.\ extended such full-stack comparisons across several real systems~\cite{murali2019fullstack}. Single-number and volumetric metrics include quantum volume~\cite{cross2019qv} and the capability measurements of Proctor et al., which showed that error rates inferred from random circuits do not predict the performance of structured programs~\cite{proctor2022measuring}. Application-level suites such as SupermarQ~\cite{tomesh2022supermarq}, QASMBench~\cite{li2023qasmbench} and the QED-C application-oriented benchmarks~\cite{lubinski2023application} map fidelity against circuit width and depth on several platforms. Resch and Karpuzcu discuss why noise makes such benchmarking difficult~\cite{resch2021benchmarking}. These works compare devices; we compare each device with a simulator built from its own calibration at the time of the run.

\textit{Calibration-based prediction.} Error rates vary across qubits and links, and calibration data has been used to guide qubit allocation and movement~\cite{tannu2019notall} and error-aware compilation, where a single-number gate-fidelity metric was found to be a useful but imperfect guide~\cite{nishio2020extracting}. Georgopoulos et al.\ built a noise model from calibrated error rates, compared it with an IBM device and other noise models, and tuned its parameters to approach the hardware~\cite{georgopoulos2021modelling}. Our C1 and C2 test a calibration score and a simple error-rate rescaling on held-out later sessions and across two vendors.

\textit{Drift.} Errors fluctuate over time; Proctor et al.\ give a spectral method to detect and track drift in time-series data from quantum processors~\cite{proctor2020drift}, and Dasgupta and Humble assess temporal and spatial stability of an IBM device through histogram similarity~\cite{dasgupta2020stability}. We measure drift at the level of application circuits over seven sessions on three current devices, together with the calibration captured for each run.

\section{Setup}

\subsection{Devices}
Two IBM Heron r2 processors (\texttt{ibm\_marrakesh}, \texttt{ibm\_kingston}; 156 qubits, heavy-hex coupling, native two-qubit gate CZ) accessed through the IBM Quantum Open Plan, and IQM Garnet (20 qubits, square lattice, native gates PRX and CZ) accessed through IQM Resonance. All runs used free-tier allowances (IBM: 600\,s of QPU time per rolling 28 days; IQM: 30 credits per month). Trapped-ion devices were not included: the access available to us would have covered a single short session, too little for a drift study.

\subsection{Circuits}
Four families at three sizes each (Table~\ref{tab:setup}): GHZ (Hadamard plus a linear CNOT chain), Bernstein--Vazirani with a fixed secret (size includes the ancilla), Grover with a fixed marked state and the optimal number of iterations, and a QFT round trip (fixed basis state, QFT, inverse QFT), which turns the noise-insensitive uniform output of a plain QFT into a deterministic one. Ideal distributions come from exact statevector simulation. These are standard benchmarks with a known ideal output, and together they span 2 to 567 two-qubit gates after transpilation.

\begin{table}[t]
\caption{Experimental setup}
\label{tab:setup}
\centering
\begin{tabular}{@{}lll@{}}
\toprule
Item & IBM (Marrakesh, Kingston) & IQM Garnet \\
\midrule
Circuits & \multicolumn{2}{l}{GHZ 3/5/8, BV 4/6/8, Grover 3/4/5, QFT 3/5/7} \\
Shots per circuit & 8192 & 2048 \\
Sessions & 7 & 7 \\
Dates & \multicolumn{2}{l}{1 Nov -- 5 Dec 2026} \\
Two-qubit gates & 2--558 & 2--567 \\
\bottomrule
\end{tabular}
\end{table}

\subsection{Protocol}
All circuits are transpiled with Qiskit's~\cite{javadi2024qiskit} preset pass manager at optimization level~1 and a fixed transpiler seed; the same settings work unchanged on the IQM target. Layout and transpiled circuit are stored for every job. In each session the twelve circuits run as one job per device, in a random order drawn from a logged seed. Immediately before submission the device calibration is captured and stored with the job. IBM runs 8192 shots; IQM runs 2048 because of its smaller allowance, and comparisons across vendors subsample IBM counts to 2048 shots. Seven sessions ran between 1~November and 5~December 2026 at different days and times of day (US Central time): Sunday 09:20, Monday 14:20, Tuesday 19:38, Thursday 07:32, Saturday 20:38, Saturday 09:03 and Saturday 07:58. All three devices were submitted to within one minute of each other in every session. Each job stores its submission, start and end times next to the calibration snapshot, so queue time is measured rather than mixed into drift: median queue times were 39\,s (Kingston), 2\,s (Marrakesh) and 1\,s (Garnet), with a maximum of 5.5\,h (Kingston). At submission, the latest calibration was 0.2--1.3\,h old on the IBM devices and 3.7--12.7\,h old on Garnet.

\subsection{Simulators}
The noisy simulator is Qiskit Aer's density-matrix method with a noise model built from the stored snapshot of that session (\texttt{NoiseModel.from\_backend\_properties}): depolarizing gate error plus thermal relaxation over each gate's duration, and per-qubit readout error. IQM calibration data (randomized-benchmarking fidelities, $T_1$, echo $T_2$, readout assignment errors, gate durations) is rewritten into the same form, so both vendors use one recipe. IBM Heron calibration lists the measurement as a gate whose error equals the readout error; we drop that entry so readout error is applied once. Each simulation uses the transpiled circuit as submitted, the same shot count, and 20 seeded repetitions.

\subsection{Metrics and statistics}
The primary metric is the Hellinger fidelity $F=\big(\sum_x \sqrt{p_x q_x}\big)^2$ between the observed and the ideal distribution; the released tables also hold the total variation distance and the success probability of the target bitstring. The prediction gap is $F_{\mathrm{hw}}-F_{\mathrm{sim}}$. The estimated success probability (ESP) is the product of $(1-\epsilon_g)$ over all non-virtual gates and $(1-\epsilon_r)$ over measured qubits, from the session's snapshot. Means carry percentile bootstrap 95\% CIs (10{,}000 resamples); tests are non-parametric (Kruskal--Wallis and Friedman, Wilcoxon signed-rank post hoc) with Holm correction and effect sizes.

\section{Results}
All numbers below are over seven sessions, twelve circuits and three devices (252 runs). Intervals are bootstrap 95\% CIs.

\subsection{RQ1: Prediction gap}
\begin{figure}[t]
\centering
\fig{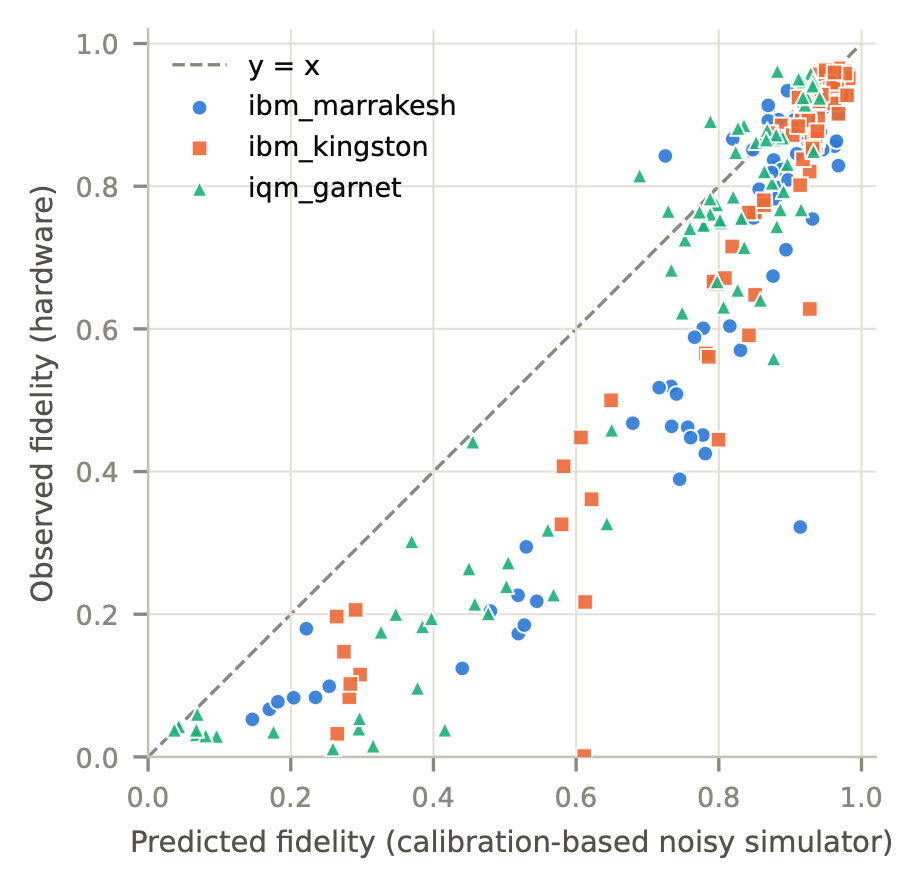}
\caption{Predicted (calibration-based noisy simulator) vs.\ observed Hellinger fidelity, one point per circuit and session (252 points), by device. Dashed: $y=x$.}
\label{fig:main}
\end{figure}

The calibration-based simulator over-predicts hardware fidelity on all three devices. Averaged over all 84 runs per device, the gap $F_{\mathrm{hw}}-F_{\mathrm{sim}}$ is $-0.087$ [$-0.110$, $-0.066$] on Kingston, $-0.114$ [$-0.141$, $-0.089$] on Marrakesh and $-0.085$ [$-0.109$, $-0.061$] on Garnet. Of the 36 device--circuit pairs, 27 have a gap whose CI lies below zero, 8 have a CI that contains zero, and one lies above zero: GHZ-3 on Garnet, $+0.03$ (Table~\ref{tab:gap}, Fig.~\ref{fig:main}).

\begin{figure}[t]
\centering
\fig{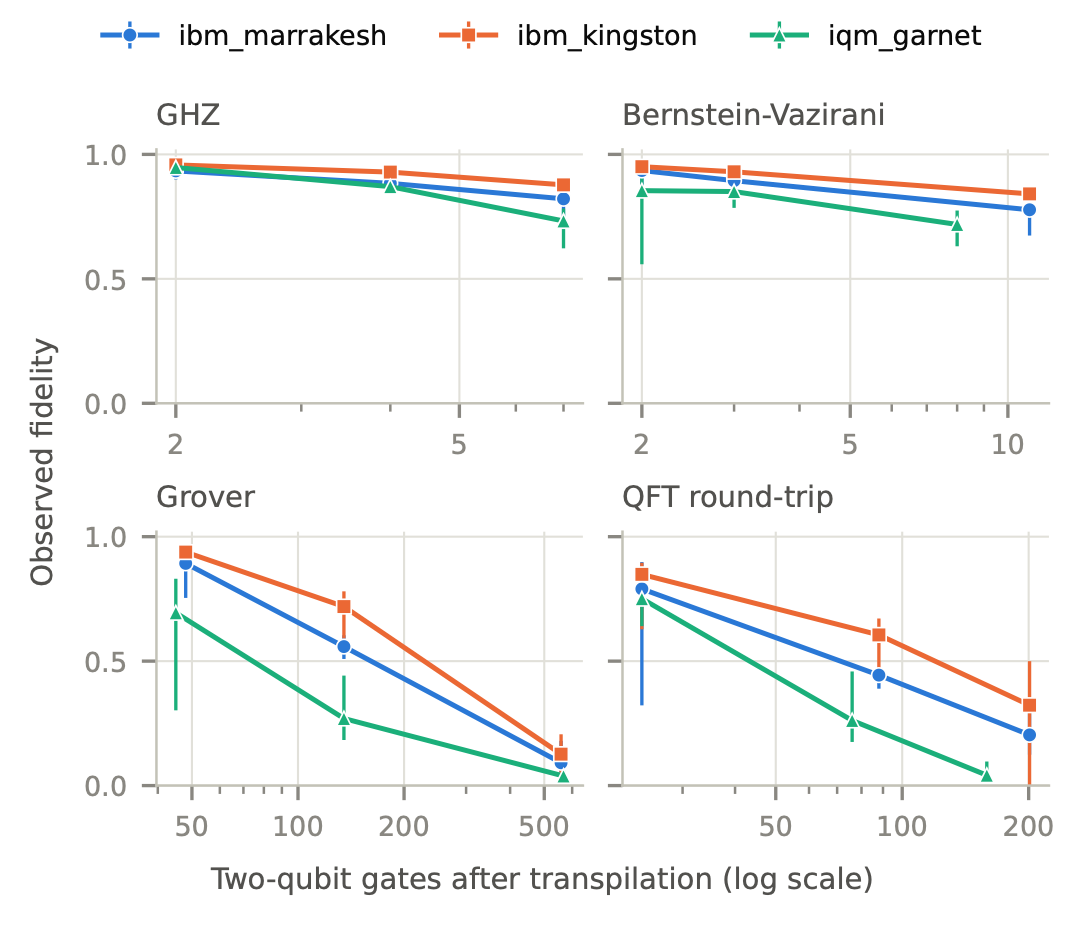}
\caption{Observed fidelity vs.\ two-qubit gate count after transpilation, by family and device. Points: mean over sessions; bars: session range.}
\label{fig:twoq}
\end{figure}

The gap grows with the number of two-qubit gates (Fig.~\ref{fig:twoq}): across the 36 pairs, Spearman's $\rho$ between the gap and the transpiled two-qubit gate count is $-0.73$ ($p<0.001$). GHZ-3/5 and BV-4/6, with at most four two-qubit gates, are within 0.07 of the simulator on every device. QFT-5, QFT-7 and Grover-4, with 76--201 two-qubit gates, miss by 0.13--0.30. Grover-5 (558--567 two-qubit gates) has a smaller gap on Garnet ($-0.03$) only because both hardware (0.04) and simulator (0.07) are close to the 0.042 that a fully mixed output would score against this circuit's ideal distribution.

\begin{table*}[t]
\caption{Prediction gap $F_{\mathrm{hw}}-F_{\mathrm{sim}}$ per circuit and device: mean over sessions with bootstrap 95\% CI, and the transpiled two-qubit gate count (median over sessions). Bold: CI excludes zero.}
\label{tab:gap}
\centering
\small
\begin{tabular}{@{}lrrrrrr@{}}
\toprule
Circuit & \multicolumn{2}{c}{Kingston} & \multicolumn{2}{c}{Marrakesh} & \multicolumn{2}{c}{Garnet} \\
\cmidrule(lr){2-3}\cmidrule(lr){4-5}\cmidrule(lr){6-7}
 & 2q & gap [95\% CI] & 2q & gap [95\% CI] & 2q & gap [95\% CI] \\
\midrule
GHZ 3 & 2 & 0.00 [$-$0.01, 0.01] & 2 & $-$0.02 [$-$0.04, 0.01] & 2 & \textbf{0.03} [0.01, 0.05] \\
GHZ 5 & 4 & $-$0.01 [$-$0.01, 0.00] & 4 & $-$0.02 [$-$0.05, 0.01] & 4 & 0.01 [$-$0.01, 0.02] \\
GHZ 8 & 7 & \textbf{$-$0.02} [$-$0.03, $-$0.01] & 7 & $-$0.02 [$-$0.09, 0.04] & 7 & \textbf{$-$0.04} [$-$0.07, $-$0.02] \\
BV 4 & 2 & \textbf{$-$0.03} [$-$0.04, $-$0.02] & 2 & \textbf{$-$0.04} [$-$0.06, $-$0.02] & 2 & \textbf{$-$0.06} [$-$0.15, 0.00] \\
BV 6 & 3 & \textbf{$-$0.04} [$-$0.05, $-$0.03] & 3 & \textbf{$-$0.06} [$-$0.08, $-$0.04] & 3 & 0.01 [$-$0.03, 0.05] \\
BV 8 & 11 & \textbf{$-$0.09} [$-$0.10, $-$0.07] & 11 & \textbf{$-$0.10} [$-$0.13, $-$0.07] & 8 & \textbf{$-$0.06} [$-$0.11, $-$0.01] \\
Grover 3 & 48 & \textbf{$-$0.02} [$-$0.04, $-$0.01] & 48 & \textbf{$-$0.05} [$-$0.10, $-$0.01] & 45 & \textbf{$-$0.12} [$-$0.14, $-$0.09] \\
Grover 4 & 135 & \textbf{$-$0.13} [$-$0.18, $-$0.09] & 135 & \textbf{$-$0.21} [$-$0.23, $-$0.19] & 135 & \textbf{$-$0.21} [$-$0.27, $-$0.13] \\
Grover 5 & 558 & \textbf{$-$0.15} [$-$0.19, $-$0.11] & 558 & \textbf{$-$0.11} [$-$0.13, $-$0.08] & 567 & \textbf{$-$0.03} [$-$0.05, $-$0.01] \\
QFT 3 & 24 & \textbf{$-$0.08} [$-$0.16, $-$0.04] & 24 & \textbf{$-$0.13} [$-$0.29, $-$0.05] & 24 & $-$0.06 [$-$0.13, 0.01] \\
QFT 5 & 88 & \textbf{$-$0.19} [$-$0.25, $-$0.14] & 88 & \textbf{$-$0.30} [$-$0.34, $-$0.27] & 76 & \textbf{$-$0.22} [$-$0.27, $-$0.19] \\
QFT 7 & 201 & \textbf{$-$0.29} [$-$0.41, $-$0.19] & 201 & \textbf{$-$0.30} [$-$0.33, $-$0.28] & 159 & \textbf{$-$0.26} [$-$0.31, $-$0.22] \\
\bottomrule
\end{tabular}
\end{table*}

\subsection{RQ2: Drift across sessions}
The device ranking did not change: on fidelity at 2048 matched shots, Kingston ranked first, Marrakesh second and Garnet third in all seven sessions. A Friedman test over the 84 circuit--session blocks gives $\chi^2=101.2$, $p<0.001$, Kendall's $W=0.60$. Median pairwise differences are 0.037 (Kingston$-$Marrakesh), 0.077 (Marrakesh$-$Garnet) and 0.121 (Kingston$-$Garnet), all with $p_{\mathrm{Holm}}<0.001$ (Table~\ref{tab:tests}).

\begin{figure}[t]
\centering
\fig{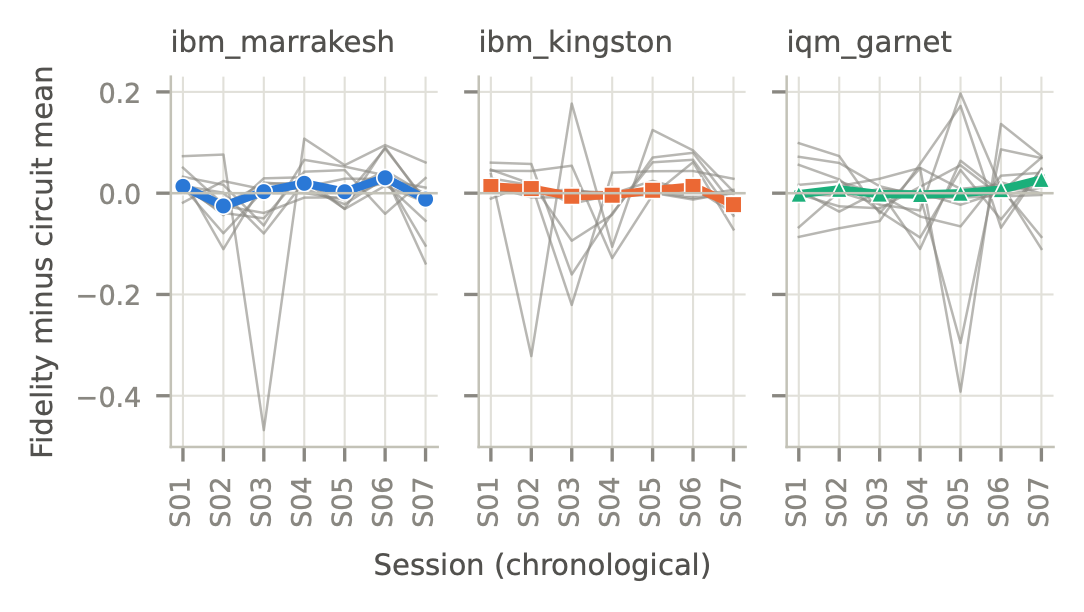}
\caption{Fidelity across sessions relative to each circuit's own mean, per device. Grey: individual circuits; coloured: median.}
\label{fig:drift}
\end{figure}

How much results move between sessions differs by device (Fig.~\ref{fig:drift}). The median coefficient of variation across circuits is 0.022 on Kingston, 0.064 on Marrakesh and 0.120 on Garnet. The largest variation is on deep, low-fidelity circuits: QFT-7 has a CV of 0.68 on Garnet and 0.52 on Kingston, where its fidelity ranged from 0.001 to 0.50 across sessions, and Grover-5 has 0.45--0.49 on both IBM devices. With circuits as blocks, sessions differ on Kingston (Friedman $W=0.28$, $p_{\mathrm{Holm}}=0.005$) and Marrakesh ($W=0.39$, $p_{\mathrm{Holm}}<0.001$) but not on Garnet ($W=0.08$, $p_{\mathrm{Holm}}=0.47$). A Kruskal--Wallis test that pools circuits finds no session effect on any device ($p_{\mathrm{Holm}}=1.0$), because the spread between circuits is far larger than the spread between sessions.

Calibration values explain little of this variation. Across all 252 runs, Spearman's $\rho$ between observed fidelity and the mean two-qubit gate error of the qubits used is $-0.29$ ($p<0.001$); for the mean readout error of the measured qubits it is $-0.04$ ($p=0.49$). Both correlations pool circuits of different size and layout, so they mix differences between qubit sets with drift over time.

\begin{table}[t]
\caption{Statistical tests. Sessions: per device, across sessions (Friedman with circuits as blocks). Devices: fidelity at 2048 matched shots, (circuit, session) as blocks; post hoc Wilcoxon signed-rank. K--W: Kruskal--Wallis. Holm correction across the three devices for each session test, and across the three pairs post hoc.}
\label{tab:tests}
\centering
\footnotesize
\setlength{\tabcolsep}{3pt}
\begin{tabular}{@{}llrrl@{}}
\toprule
Comparison & Test & Stat. & $p_{\mathrm{Holm}}$ & Effect \\
\midrule
Sessions, Kingston & K--W & 1.1 & 1.000 & $\varepsilon^2$ = 0.01 \\
Sessions, Kingston & Friedman & 20.5 & 0.005 & $W$ = 0.28 \\
Sessions, Marrakesh & K--W & 2.7 & 1.000 & $\varepsilon^2$ = 0.03 \\
Sessions, Marrakesh & Friedman & 27.9 & $<$0.001 & $W$ = 0.39 \\
Sessions, Garnet & K--W & 0.8 & 1.000 & $\varepsilon^2$ = 0.01 \\
Sessions, Garnet & Friedman & 5.6 & 0.469 & $W$ = 0.08 \\
\midrule
Devices (3) & Friedman & 101.2 & $<$0.001 & $W$ = 0.60 \\
Kingston vs Marrakesh & Wilcoxon & 208 & $<$0.001 & $r$ = 0.88 \\
Kingston vs Garnet & Wilcoxon & 60 & $<$0.001 & $r$ = 0.97 \\
Marrakesh vs Garnet & Wilcoxon & 344 & $<$0.001 & $r$ = 0.81 \\
\bottomrule
\end{tabular}
\end{table}

\subsection{C1: Predictive score}
\begin{figure}[t]
\centering
\fig{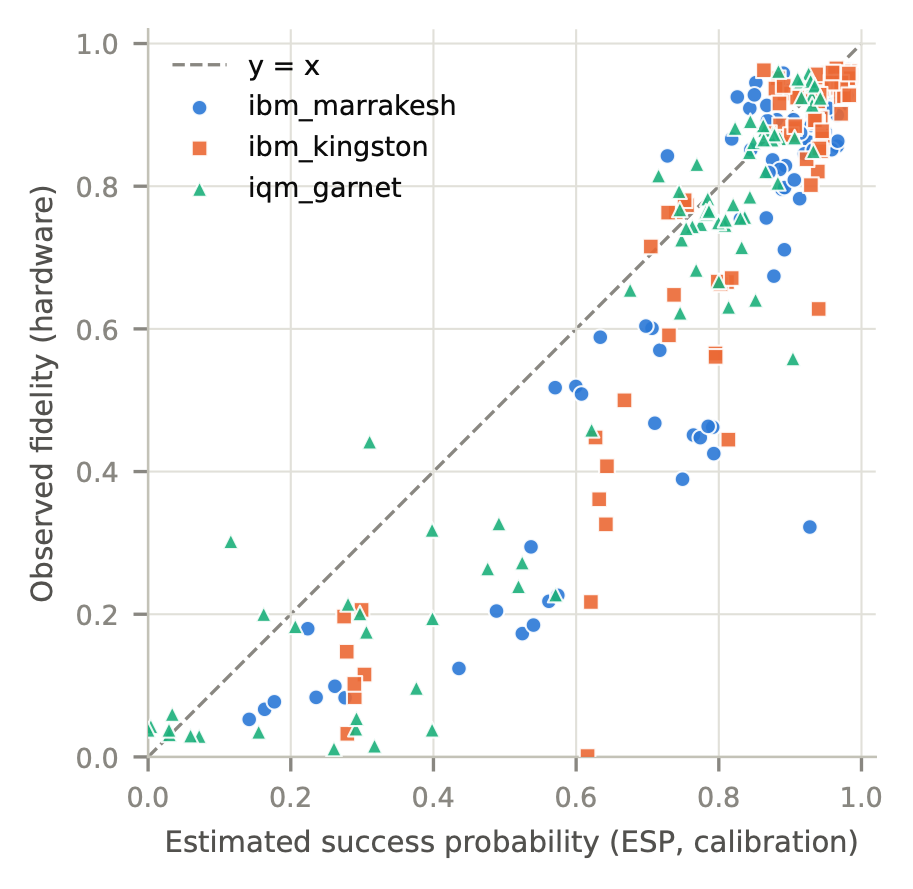}
\caption{Estimated success probability (ESP) from calibration vs.\ observed fidelity.}
\label{fig:esp}
\end{figure}

Both calibration-based predictors order runs by fidelity well (Fig.~\ref{fig:esp}). Spearman's $\rho$ with observed fidelity is 0.91 for the noisy simulator and 0.88 for ESP, against $-0.83$ for the two-qubit gate count and $-0.79$ for depth times two-qubit count ($n=252$, all $p<0.001$). For prediction we fit observed fidelity as a linear function of each predictor and leave one session out (seven folds). The held-out mean absolute error and $R^2$ are 0.079 and 0.88 for the simulator, 0.085 and 0.85 for ESP, 0.143 and 0.62 for the two-qubit count, and 0.196 and 0.35 for depth times two-qubit count. ESP, a product of calibration numbers that needs no simulation, comes within 0.006 MAE of the full noisy simulator.

\subsection{C2: Simulator correction}
We fit one scale factor for two-qubit gate error ($s_{2q}$, grid 0.5--6) and one for readout error ($s_{r}$, grid 0.5--3) per device on the first three sessions and test on the four later ones (48 runs per device). The fitted factors are $(s_{2q}, s_{r}) = (3.0, 1.25)$ for Kingston, $(4.0, 0.75)$ for Marrakesh and $(1.5, 1.0)$ for Garnet. On the held-out sessions the correction lowers the mean absolute gap from 0.082 to 0.042 on Kingston, from 0.111 to 0.054 on Marrakesh and from 0.110 to 0.063 on Garnet. The mean signed gap moves from $-0.080$, $-0.107$ and $-0.088$ to $+0.017$, $+0.005$ and $-0.009$, so factors fitted on the first three sessions (1--3 November) still removed most of the bias up to a month later. On the IBM devices the reported two-qubit error had to be scaled by 3--4 to match the hardware.

\subsection{RQ3: Shots}
\begin{figure}[t]
\centering
\fig{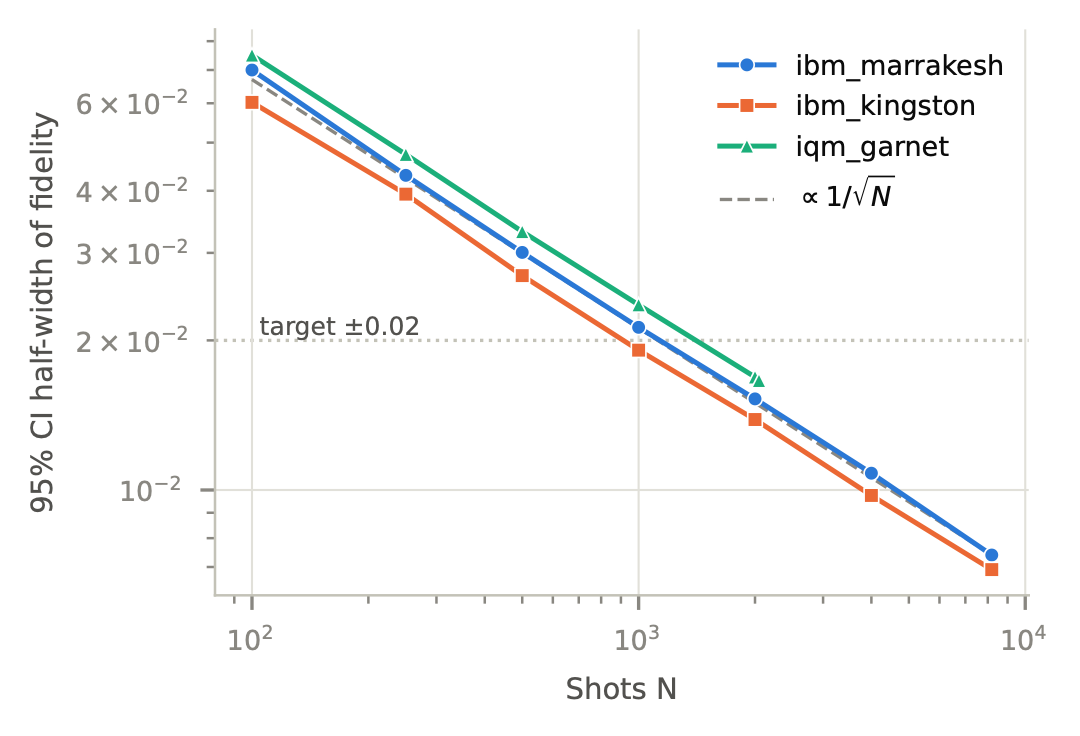}
\caption{95\% CI half-width of the fidelity vs.\ shots, from seeded multinomial resampling (bootstrap) of the recorded counts.}
\label{fig:shots}
\end{figure}

The CI half-width of the fidelity falls as $N^{b}$ with $b$ between $-0.52$ and $-0.48$ for every device--circuit pair, close to the $1/\sqrt{N}$ law (Fig.~\ref{fig:shots}). Scaling from the largest shot count with $1/\sqrt{N}$, a half-width of $\pm0.02$ needs 377--2391 shots on the IBM devices (most for QFT-5 on Marrakesh) and 323--1909 on Garnet. At the shot counts used, the half-widths were 0.004--0.011 on IBM (8192 shots) and 0.008--0.019 on Garnet (2048 shots).

\section{Discussion and Limitations}
\textit{Implications.} A calibration-based simulator is a good guide to the ordering of circuits and devices (Spearman 0.91) but an optimistic one in absolute terms: for QFT-5, QFT-7 and Grover-4, hardware came in 0.13--0.30 below the prediction. Because the bias has a largely consistent sign, rescaling two error rates on a few early sessions removes most of it, and in our data the factors still held a month later. The fitted two-qubit factors of 3--4 on the IBM devices suggest that the noise model lacks error sources that grow with circuit depth, such as crosstalk between simultaneous gates; we did not test this. ESP gives nearly the same predictive power as full simulation at negligible cost, so it is a reasonable first filter for choosing devices or layouts. The device ranking was stable, so one session was enough to rank these three devices, but deep circuits moved by up to 0.5 in fidelity between sessions (QFT-7 on Kingston), so single-session numbers for such circuits should be read with that spread in mind.
\textit{Limitations.} The study covers seven sessions over five weeks on three specific devices; other processors, firmware or calibration procedures may behave differently. Garnet ran 2048 shots against 8192 on IBM because of its smaller free allowance; cross-vendor comparisons use matched 2048-shot subsamples. We used one transpilation setting, and other settings change two-qubit counts and with them the gaps. Calibration was captured at submission, not at execution: 13 of the 21 jobs started within a minute, but 6 waited more than an hour, up to 5.5\,h. The correction factors absorb all simulator approximations, including the conversion of IQM calibration data into the IBM format, so they do not measure any single physical error. The calibration--fidelity correlations pool circuits of different size and layout.

\section{Conclusion}
On two IBM Heron processors and IQM Garnet, a simulator built from each job's own calibration ranked circuits and devices well but over-predicted fidelity, by up to 0.30 on deep circuits. Device rankings were stable across seven sessions while absolute results drifted, mostly in ways the calibration did not show. A calibration-only score predicted nearly as well as simulation, and a two-parameter correction fitted early in the study still roughly halved the simulator's error a month later. The raw counts and calibration snapshots are released so that these results can be checked and extended.

\section*{Data and Code Availability}
Raw job records (counts, transpiled circuits, layouts, calibration snapshots, timestamps), processed tables and all code are available at \url{https://github.com/asif-saad/qbench}.

\bibliographystyle{IEEEtran}
\bibliography{refs}

\end{document}